\documentclass[pdflatex,sn-mathphys-num]{sn-jnl}

\usepackage{graphicx}%
\usepackage{multirow}%
\usepackage{amsmath,amssymb,amsfonts}%
\usepackage{amsthm}%
\usepackage{mathrsfs}%
\usepackage[title]{appendix}%
\usepackage{xcolor}%
\usepackage{textcomp}%
\usepackage{manyfoot}%
\usepackage{booktabs}%
\usepackage{algorithm}%
\usepackage{algorithmicx}%
\usepackage{algpseudocode}%
\usepackage{listings}%
\usepackage{physics}
\usepackage{bm}
\usepackage{tikz}
\usepackage{hyperref}
\usepackage{titlesec}

\usepackage{geometry}
\usepackage{amsmath,amssymb,amsthm}
\usepackage{geometry}
\usepackage{physics}
\usepackage{bm}
\usepackage{tikz}
\usepackage{hyperref}
\usepackage{titlesec}

\usepackage{bm}
\usepackage{amsmath,amssymb,amsthm}
\usepackage{geometry}
\usepackage{physics}
\usepackage{bm}
\usepackage{tikz}
\usepackage{hyperref}
\usepackage{titlesec}
\usepackage{amsmath,amssymb,amsthm}
\usepackage{geometry}
\usepackage{physics}
\usepackage{bm}
\usepackage{tikz}
\usepackage{hyperref}
\usepackage{titlesec}
\usepackage{amssymb}

\usepackage{graphicx}%
\usepackage{multirow}%
\usepackage{amsmath,amssymb,amsfonts}%
\usepackage{amsthm}%
\usepackage{mathrsfs}%
\usepackage[title]{appendix}%
\usepackage{xcolor}%
\usepackage{textcomp}%
\usepackage{manyfoot}%
\usepackage{booktabs}%
\usepackage{algorithm}%
\usepackage{algorithmicx}%
\usepackage{algpseudocode}%
\usepackage{listings}%
\usepackage{graphicx}%
\usepackage{multirow}%
\usepackage{amsmath,amssymb,amsfonts}%
\usepackage{amsthm}%
\usepackage{mathrsfs}%
\usepackage[title]{appendix}%
\usepackage{xcolor}%
\usepackage{textcomp}%
\usepackage{manyfoot}%
\usepackage{booktabs}%
\usepackage{algorithm}%
\usepackage{algorithmicx}%
\usepackage{algpseudocode}%
\usepackage{listings}%
\usepackage{bm,physics}
\usepackage{amsmath,amssymb}
\usepackage{ulem, color}
\usepackage{amsmath}

\begin{document}

\title[Article Title]{Geometry of Quantum Resonances and the Origin of Lifetime: Elevating the Complex Scaling Method to Extra Dimensions}

\author*[1]{\fnm{Shigeo } \sur{Ohkubo}}\email{ohkubo@rcnp.osaka-u.ac.jp}


\affil*[1]{\orgdiv{Research Center for Nuclear Physics}, \orgname{Osaka University}, \orgaddress{\street{Mihogaoka}, \city{Ibaraki}, \postcode{567-0047}, \state{Osaka}, \country{Japan}}}

 


\abstract{
  The Complex Scaling Method (CSM) provides an indispensable tool for calculating quantum resonances via complex coordinate rotation ($r \to r e^{i\theta}$). Long regarded as a mathematical regularization, we establish a rigorous five-dimensional (5D) physical spacetime interpretation of CSM based on the general relativistic metric $ds^2 = g_{\mu\nu} dx^\mu dx^\nu + r^2 dw^2$. Unlike standard Kaluza--Klein theories with a fixed compactification radius, this metric defines a scale-dependent $S^1$ radius $R_{\text{KK}}(r) = r$ whose energy scale $E_{\text{KK}} \sim \hbar c / R_{\text{KK}}$ dynamically adapts across atomic, nuclear, and hadronic systems. We prove that CSM is the projection of unitary 5D dynamics onto effective 4D non-Hermitian physics, where spatial Kaluza--Klein modes form a potential barrier hosting quasi-bound states and the resonance decay width $\Gamma$ exactly equals the probability flux leaking into the fifth dimension. This geometric formulation unveils a unified physical origin of finite lifetimes and quantum resonances.
  }

\keywords{Complex scaling method, Hermitian metric, Extra dimensions, Quantum resonances}
\maketitle

\section{Introduction}

Resonance phenomena are ubiquitous across quantum physics and play a fundamental role in chemistry, atomic physics, nuclear physics, and hadron physics \cite{Ho1983,Moiseyev1998,Hatano2008,Kruppa1990,Aoyama2006,Myo2014,Myo2020,Myo2026}. Unlike stable bound states, which are square-integrable and comfortably reside within the standard $L^2$ Hilbert space, resonance states are inherently unstable decay processes characterized by complex energy eigenvalues:
\begin{equation}
E = E_R - \frac{i}{2}\Gamma,
\end{equation}
where $E_R$ denotes the resonance energy and $\Gamma$ represents the decay width (inversely proportional to the resonance lifetime).

Because energy is continuously lost to the continuum, the wave function of a resonance state develops an outgoing wave tail that grows exponentially at asymptotic distances:
\begin{equation}
\psi(r) \sim e^{ikr} \quad \text{with} \quad k = k_r - i k_i \quad (k_i > 0).
\end{equation}
Consequently, $\psi(r) \sim e^{k_i r} e^{ik_r r}$ diverges as $r \to \infty$. This exponential divergence poses a severe theoretical challenge: the state norm cannot be defined in the conventional sense, the standard quantum-mechanical probability interpretation breaks down, and direct variational or matrix-diagonalization approaches become inapplicable.

The theoretical description of resonance states has long been a central problem in quantum mechanics.  {Originally, Gamow \cite{Gamow1928,Gamow1929} introduced complex-energy states to describe nuclear $\alpha$ decay based on a time-dependent picture of the decaying wave function. In contrast, Siegert \cite{Siegert1939} formulated a stationary framework in which resonance states are directly obtained by solving the time-independent Schr{\"o}dinger equation subject to purely outgoing-wave boundary conditions,} which naturally yield complex eigenvalues and effective non-Hermitian Hamiltonians \cite{Moiseyev2011}.

Among various theoretical tools, the Complex Scaling Method (CSM) has emerged as one of the most powerful and versatile approaches. Historically grounded in the pioneering works of  {Hartree \textit{et al.} \cite{Hartree1944,Hartree1945,Hartree1949A,Hartree1949B,Connor1983}, Nuttall and Cohen \cite{Nuttall1969}, and} Aguilar, Balslev, and Combes (the ABC theorem) \cite{Aguilar1971,Balslev1971,Simon1972}, the CSM introduces a similarity transformation operator $U(\theta)$ that rotates the radial coordinate into the complex plane:
\begin{equation}
\label{eq:csm_rot}
r \longrightarrow r e^{i \theta}.
\end{equation}
Under this transformation, the original Schr{\"o}dinger equation $H \psi = E \psi$ is mapped onto a complex-scaled equation:
\begin{equation}
\label{eq:csm_eq}
H(\theta) \psi_\theta = E \psi_\theta,
\end{equation}
where $H(\theta) = U(\theta) H U^{-1}(\theta)$ and $\psi_\theta = U(\theta) \psi$.

%

When the scaling angle $\theta$ satisfies $\tan \theta > k_i / k_r$, the exponentially growing tail of the resonance wave function is rotated into an exponentially decaying function:
\begin{equation}
\psi(r e^{i \theta}) \sim e^{i(k_r - i k_i)r(\cos \theta + i \sin \theta)} \sim e^{-r(k_r \sin \theta - k_i \cos \theta)}.
\end{equation}
Through this analytical continuation, resonance states are effectively regularized into square-integrable ($L^2$) wave functions, enabling them to be computed alongside bound states using conventional square-integrable basis expansions. The ABC theorem guarantees that while the continuous scattering spectrum rotates downward by an angle of $2\theta$ in the complex energy plane, discrete complex resonance eigenvalues remain strictly stationary with respect to $\theta$, provided $\theta$ is sufficiently large.

CSM has been successfully applied to atomic autoionization, molecular resonances, and nuclear resonant structures \cite{Ho1983,Moiseyev1998,Hatano2008,Kruppa1990,Aoyama2006,Myo2014,Myo2020,Myo2026}. In nuclear physics, near-threshold cluster structures dictated by the Ikeda threshold rule \cite{Ikeda1968,Suppl1972,Suppl1980,Horiuchi1972,Suppl1998,Ohkubo1999} are comprehensively described by CSM within a unified framework of bound and unbound open systems \cite{Kruppa1990,Ohkubo2002,Ohkubo2004,Aoyama2006,Myo2014,Myo2020,Myo2026}. More recently, CSM has been extended to strange and charm hadron resonances under strong interactions \cite{Dote2017,Maeda2018,Cheng2023}, as well as to cosmological settings, such as quasi-normal modes of black hole gravitational wave ringdowns \cite{Ogawa2026}.

Despite its widespread success, CSM has traditionally been viewed as a purely mathematical regularization technique—a functional change of variables performed to ensure integral convergence. Fundamental questions remain unanswered: What is the true physical origin of non-Hermiticity in resonance problems? Standard quantum mechanics assumes that the Hamiltonian of an isolated physical system is Hermitian and time evolution is unitary. Why, then, do resonance phenomena fundamentally require a non-Hermitian framework? Is non-Hermiticity fundamental, or is it an effective four-dimensional manifestation resulting from the projection of higher-dimensional unitary dynamics?

In this paper, we propose a conceptual shift: the scaling parameter $\theta$ is elevated from an auxiliary mathematical parameter to a physical extra dimension. By constructing a five-dimensional (5D) general relativistic metric whose line element naturally embeds the complex rotation of 4D Minkowski spacetime, we establish a novel geometrical foundation for CSM. Solving the 5D Klein--Gordon equation in this warped metric reveals that the effective 4D equation coincides exactly with the non-Hermitian resonance equation under outgoing boundary conditions. The underlying 5D theory remains fully Hermitian and unitary, whereas the non-Hermiticity in 4D arises naturally via dimensional projection. Furthermore, we prove that the decay width $\Gamma$ is precisely equivalent to the probability flux leaking into the fifth dimension, with Kaluza--Klein modes governing the emergence of 4D resonances. This geometric formulation offers a unified perspective on the nature of quantum resonances and the fundamental origin of their finite lifetimes.

The paper is organized as follows. Section~\ref{sec:metric} introduces the 5D spacetime metric corresponding to CSM and derives the 5D Klein--Gordon equation. Section~\ref{sec:resonances} details the dimensional reduction to the 4D non-Hermitian resonance equation. Section~\ref{sec:flux} proves the identity between the resonance decay width and the probability flux into the extra dimension. Discussions are given in Section~\ref{sec:discussion}.  Finally, conclusions and future outlook are presented in Section~\ref{sec:conclusion}.

\section{Geometric formulation with an extra fifth dimension \label{sec:metric}}

Let the three-dimensional radial coordinate $r$ be analytically continued into the complex plane via a dynamical scaling angle $w$, such that $r \to r e^{iw}$. Unlike the traditional CSM where $w$ is treated as a static global parameter $\theta$, we consider both the radial magnitude $r$ and the angle $w$ as local dynamical coordinates. Consequently, the differential $dr$ generalizes to a complex-valued differential:
\begin{equation}
\label{eq:dr_complex}
dr \longrightarrow e^{iw} dr + i r e^{iw} dw.
\end{equation}
Since Eq.~(\ref{eq:dr_complex}) is complex-valued, taking a naive square ($dr^2$) would yield a complex line element, which lacks a direct physical interpretation. To construct a well-defined, real-valued physical distance (i.e., a true geometric norm), we define a Hermitian metric by multiplying $dr$ by its complex conjugate $dr^*$:
\begin{equation}
dr^* \longrightarrow e^{-iw} dr - i r e^{-iw} dw.
\end{equation}
The cross-multiplication $dr \cdot dr^*$ naturally eliminates the phase factors $e^{\pm iw}$:
\begin{equation}
dr \cdot dr^* \longrightarrow dr^2 + r^2 dw^2.
\end{equation}

Embedding this radial Hermitian structure into the flat four-dimensional Minkowski spacetime $\mathcal{M}_4$ with metric $\eta_{\mu\nu}$, we arrive at a real, positive-definite five-dimensional (5D) line element:
\begin{equation}
\label{eq:5D_metric}
ds^2 = -dt^2 + dr^2 + r^2 d\Omega^2 + r^2 dw^2,
\end{equation}
where $d\Omega^2 = d\theta^2 + \sin^2\theta d\phi^2$ represents the standard two-sphere metric.

Eq.~\eqref{eq:5D_metric} can be written compactly as
\begin{align}
ds^2 = &g_{\mu\nu}(x) dx^\mu dx^\nu + r^2 dw^2\\
 = &g_{AB} dx^A dx^B
 \quad (A, B = 0, 1, 2, 3, 5),
\label{metric}
\end{align}
where $x^A = (t, r, \theta, \phi, w)$ and $w$ denotes the dimensionless fifth coordinate. In this unified 5D spacetime, the extra-dimensional component of the metric is strictly real and positive-definite. Thus, CSM is reformatted into a general-relativistic problem in a 5D spacetime with a warped extra-dimensional scale factor proportional to $r^2$.

\subsection{Five-dimensional Klein--Gordon equation and Kaluza--Klein modes}

The covariant Klein--Gordon equation in this five-dimensional spacetime is given by
\begin{equation}
\left( \Box_5 - m^2 \right) \Phi = 0,
\label{KG5}
\end{equation}
where $m$ is the 5D fundamental mass, and the 5D d'Alembertian operator is defined as
\begin{equation}
\Box_5 = \frac{1}{\sqrt{-g}} \partial_A \left( \sqrt{-g} g^{AB} \partial_B \right).
\end{equation}
For the metric in Eq.~\eqref{metric}, the inverse metric component for the extra dimension is $g^{55} = 1/r^2$, and $g = \det(g_{AB}) = -r^6 \sin^2\theta$. Consequently, the 5D d'Alembertian decomposes as
\begin{equation}
\Box_5 = \Box_4 + \frac{1}{r^2} \frac{\partial^2}{\partial w^2},
\label{Dalembert}
\end{equation}
where $\Box_4$ denotes the standard 4D d'Alembertian operator.

We seek a separable solution of the form
\begin{equation}
\Phi(t, r, \theta, \phi, w) = e^{-i\mathcal{E}t} Y_{\ell m}(\theta, \phi) R(r) W(w).
\label{separation}
\end{equation}
Imposing periodicity along the compact fifth coordinate, $W(w + 2\pi) = W(w)$, the extra-dimensional mode functions take the Fourier form:
\begin{equation}
W(w) = e^{inw}, \qquad n = 0, \pm 1, \pm 2, \dots.
\label{Fourier}
\end{equation}
Evaluating $\partial^2 W / \partial w^2 = -n^2 W$ and substituting Eq.~(\ref{separation}) into Eq.~(\ref{KG5}), we obtain
\begin{equation}
\left[ \Box_4 - m_n^2(r) \right] \phi_n(x) = 0,
\label{KG4}
\end{equation}
where $\phi_n(x) = e^{-i\mathcal{E}t} Y_{\ell m}(\theta, \phi) R(r)$ and the effective position-dependent 4D mass $m_n(r)$ is identified as
\begin{equation}
m_n^2(r) = m^2 + \frac{n^2}{r^2}.
\label{eq:KKmass}
\end{equation}

Unlike standard Kaluza--Klein (KK) compactifications \cite{Kaluza1921,Klein1926a,Klein1926b} where KK modes yield constant mass shifts, the effective KK mass here is inherently $r$-dependent due to the spatial warping of the extra dimension. Near the origin ($r \to 0$), the KK modes become infinitely massive, whereas at asymptotic distances ($r \to \infty$), their masses approach the 5D bulk mass $m$.

Defining the reduced radial wave function $u(r) = r R(r)$ and introducing a spherically symmetric potential $V(r)$, the radial equation derived from Eq.~\eqref{KG4} becomes
\begin{equation}
\left[ -\frac{d^2}{dr^2} + \frac{\ell(\ell+1)}{r^2} + \frac{n^2}{r^2} + m^2 + 2mV(r) \right] u(r) = \mathcal{E}^2.
\label{Radial}
\end{equation}
The extra fifth-dimensional motion manifests in four dimensions as an additional effective centrifugal-like interaction, corresponding to the Kaluza--Klein potential:
\begin{equation}
V_{\text{KK}}(r) = \frac{n^2}{r^2}.
\label{KKpot}
\end{equation}

To take the nonrelativistic limit, we express the relativistic energy as $\mathcal{E} = m + E$, with $|E| \ll m$. Retaining terms up to first order in $E/m$, we approximate
\begin{equation}
\mathcal{E}^2 - m^2 = 2mE + E^2 \simeq 2mE.
\end{equation}
Restoring $\hbar$ for clarity, Eq.~\eqref{Radial} reduces to the nonrelativistic radial Schrödinger equation:
\begin{equation}
\left[ -\frac{\hbar^2}{2m} \frac{d^2}{dr^2} + \frac{\hbar^2}{2m} \frac{\ell(\ell+1) + n^2}{r^2} + V(r) \right] u(r) = E u(r).
\label{eq:NRschrodinger}
\end{equation}

\subsection{Physical interpretation of the Kaluza--Klein mode and the $n^2/r^2$ potential}

The position-dependent Kaluza--Klein (KK) potential in Eq.~\eqref{KKpot} constitutes one of the central results of this work. This $r$-dependent potential arises naturally because the compact extra dimension possesses a metric component $g_{55} = r^2$. Consequently, the kinetic operator along the extra coordinate $w$ contributes an effective energy term:
\begin{equation}
E_w = g^{55} \left( - \frac{\partial^2}{\partial w^2} \right) = \frac{n^2}{r^2}.
\end{equation}
Mathematically, this term shares the exact radial dependence of the 3D centrifugal barrier $\ell(\ell+1)/r^2$. Thus, the total effective barrier becomes
\begin{equation}
V_{\text{eff}}^{(\ell, n)}(r) = \frac{\ell(\ell+1) + n^2}{r^2}.
\label{eq:eff_pot}
\end{equation}
In this framework, the integer $n$ can be interpreted as an {\it internal angular momentum} associated with the compact extra dimension $S^1$.

When the extra dimension is absent (or when considering only the $n=0$ zero mode), the formulation reduces to standard 4D scattering theory without complex scaling. In contrast, when the extra dimension is dynamically involved, Kaluza--Klein modes ($n \neq 0$) come into play.

The effective potential in Eq.~\eqref{eq:eff_pot} diverges as $r \to 0$, creating an effective centrifugal-like barrier. As a consequence, the radial equation admits quasi-bound solutions that remain localized at finite radial distances while leaking outward at asymptotic boundaries—the hallmark of quantum resonances. Therefore, rotating the radial coordinate by a complex scaling angle in four dimensions corresponds physically to exciting massive Kaluza--Klein modes in the 5D bulk.

In the following sections, we will demonstrate that the complex scaling transformation, outgoing boundary conditions, and complex eigenvalue spectra all emerge as direct consequences of this five-dimensional geometry.

\section{Emergence of four-dimensional resonance states via Kaluza--Klein modes \label{sec:resonances}}
\begin{figure}[b!]
\centering
\includegraphics[keepaspectratio,width=6.0cm] {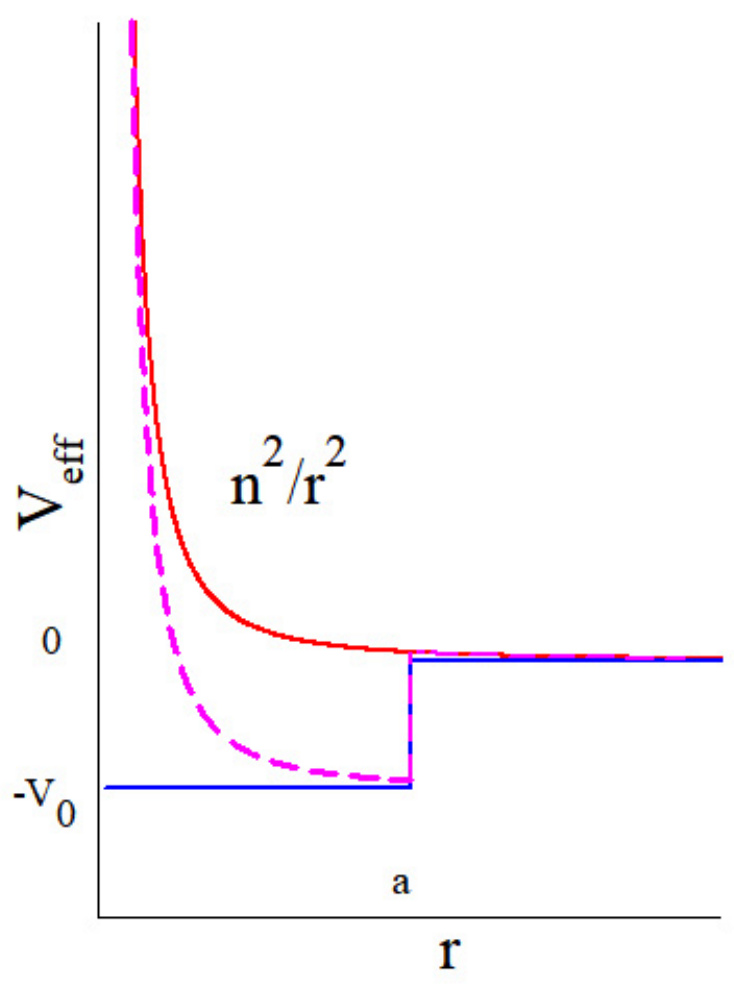}
 \protect\caption{\label{fig:KKpot} Schematic illustration of the effective potential $V_{\text{eff}}(r)$ for $\ell=0$. The Kaluza--Klein potential $n^2/r^2$ (red solid line) combines with the finite square-well potential $V(r)$ (blue solid line) to form the total effective potential $V_{\text{eff}} = V(r) + n^2/r^2$ (pink dashed line), creating a potential barrier that hosts quasi-bound resonance states.
 }
 \end{figure}

In this section, we demonstrate how resonance states emerge naturally from the five-dimensional wave equation formulated in Section~\ref{sec:metric}. For simplicity and physical clarity, we consider a spherically symmetric finite square-well potential:
\begin{equation}
V(r) = 
\begin{cases}
-V_0, & r < a, \\
0, & r > a,
\end{cases}
\label{well}
\end{equation}
where $V_0 > 0$ and $a$ denote the potential depth and radius, respectively.

Substituting Eq.~\eqref{well} into the radial equation, Eq.~\eqref{eq:NRschrodinger}, yields the internal wave equation inside the potential well ($r < a$):
\begin{equation}
\left[ \frac{d^2}{dr^2} + k_i^2 - \frac{\lambda(\lambda+1)}{r^2} \right] u_i(r) = 0,
\end{equation}
where $k_i^2 = 2m(E + V_0)/\hbar^2$ and the effective angular momentum quantum number $\lambda$ is defined by
\begin{equation}
\lambda(\lambda+1) = \ell(\ell+1) + n^2.
\end{equation}
Outside the potential well ($r > a$), the radial equation reduces to
\begin{equation}
\left[ \frac{d^2}{dr^2} + k_o^2 - \frac{\lambda(\lambda+1)}{r^2} \right] u_o(r) = 0,
\end{equation}
with asymptotic wave number $k_o^2 = 2mE/\hbar^2$.

The regular solution inside the well ($r < a$) is expressed in terms of the Riccati--Bessel function $\hat{j}_\lambda(z) = z j_\lambda(z)$:
\begin{equation}
u_i(r) = A \, \hat{j}_\lambda(k_i r).
\end{equation}
Because $\lambda > \ell$ for any non-zero Kaluza--Klein excitation ($n \neq 0$), the reduced wave function is pushed outward away from the origin by the additional effective barrier. As illustrated in Fig.~\ref{fig:KKpot}, the repulsive Kaluza--Klein potential $n^2/r^2$ creates an effective barrier that traps quasi-bound states between the origin $r=0$ and the potential edge $r=a$, from which particles can quantum-mechanically tunnel out into the region $r > a$.

Outside the potential ($r > a$), a resonance solution must satisfy the purely outgoing-wave boundary condition:
\begin{equation}
u_o(r) = B \, \hat{h}_\lambda^{(+)}(k_o r),
\label{Gamow}
\end{equation}
where $\hat{h}_\lambda^{(+)}(z) = z h_\lambda^{(+)}(z)$ represents the outgoing Riccati--Hankel function. Matching the logarithmic derivatives of $u_i(r)$ and $u_o(r)$ at $r = a$,
\begin{equation}
\left. \frac{u_i'(r)}{u_i(r)} \right|_{r=a} = \left. \frac{u_o'(r)}{u_o(r)} \right|_{r=a},
\label{matching}
\end{equation}
yields the transcendental eigenvalue equation for the system.

Unlike ordinary bound-state problems with real spectra, Eq.~\eqref{matching} admits complex energy eigenvalues:
\begin{equation}
E = E_R - \frac{i}{2}\Gamma,
\label{complexE}
\end{equation}
where $E_R$ corresponds to the resonance energy and $\Gamma$ determines the decay width.

In the standard 4D formulation  {(corresponding to $n=0$)}, the emergence of complex eigenvalues is conventionally introduced  {\textit{ad hoc} via Siegert's} outgoing-wave boundary condition, rendering the effective Hamiltonian non-Hermitian.
 {On the other hand, }in our 5D framework  {(with $n \neq 0$), the probability flux naturally flows into the extra dimension---as described in Eq.~\eqref{eq:NRschrodinger}---without requiring Siegert's outgoing-wave boundary condition, Eq.~\eqref{Gamow}; instead, a Kaluza--Klein mode with quantum number $n$ is excited along the compactified fifth dimension $S^1$. As shown in the next section, 
the decay width $\Gamma$ originates from
 the probability flux flowing into the extra dimension. 
Non-Hermiticity is not a fundamental feature of the underlying dynamics. The full 5D spacetime Hamiltonian remains strictly Hermitian and unitary, while complex eigenvalues appear in 4D as an effective boundary phenomenon arising from dimensional reduction. It should be  noted that Siegert's outgoing-wave boundary condition itself does not destroy unitarity. The apparent breakdown of unitarity and Hermiticity in 4D spacetime is not due to Siegert's condition, but is rather a direct consequence of neglecting the  Kaluza--Klein modes with $n \ge 1$.
Quantum resonances are  naturally understood as 4D holographic manifestations of unitary 5D dynamics.
}

\section{Decay width as probability flux into the extra fifth dimension \label{sec:flux}}

We now establish the central physical result of this work: the decay width $\Gamma$ of a four-dimensional quantum resonance is identically equal to the probability flux leaking into the extra fifth dimension. This equivalence follows directly from the fundamental conservation of probability in the five-dimensional spacetime.

\newtheorem{theorem}{Theorem}
\begin{theorem}
The decay width $\Gamma$ of a four-dimensional quantum resonance is precisely equal to the probability flux flowing through the compact extra fifth dimension.
\end{theorem}

\begin{proof}
The covariant 5D Klein--Gordon equation yields the conserved probability current density,
\begin{equation}
J^A = \frac{i}{2m} \left( \Phi \nabla^A \Phi^* - \Phi^* \nabla^A \Phi \right), \quad (A = 0, 1, 2, 3, 5),
\label{eq:5D_current}
\end{equation}
which satisfies the 5D continuity equation
\begin{equation}
\nabla_A J^A = 0.
\label{continuity}
\end{equation}

Integrating Eq.~\eqref{continuity} over the observable four-dimensional spatial volume $V_4$ and applying Gauss's theorem yields
\begin{equation}
\frac{dP(t)}{dt} = - \int_{\Sigma_5} J^5 \, dS,
\label{FluxEq}
\end{equation}
where
\begin{equation}
P(t) = \int_{V_4} |\Phi|^2 \, d^3x
\end{equation}
represents the total probability density localized within observable 4D spacetime, and $\Sigma_5$ denotes the boundary hypersurface encompassing the fifth dimension.

On the other hand, the probability for an unstable decay state follows the standard exponential decay law:
\begin{equation}
P(t) = P(0) e^{-\Gamma t} \implies \frac{dP(t)}{dt} = -\Gamma P(t).
\label{DecayLaw}
\end{equation}
Comparing Eq.~\eqref{FluxEq} and Eq.~\eqref{DecayLaw} yields the fundamental relation:
\begin{equation}
\boxed{
\Gamma = \frac{\displaystyle \int_{\Sigma_5} J^5 \, dS}{P}
}
\label{MainTheorem}
\end{equation}
which completes the proof.
\end{proof}

Equation~\eqref{MainTheorem} reveals that the decay width $\Gamma$ is not an intrinsic non-Hermitian imaginary artifact. Instead, it measures the probability current escaping from the 4D physical universe into the extra dimension. Consequently, the finite lifetime of a quantum state does not stem from a breakdown of fundamental Hermiticity; the full 5D Hamiltonian remains strictly Hermitian, and total probability is conserved globally.

 {
Equation~\eqref{MainTheorem} establishes a unified geometric interpretation of the conventional Siegert boundary condition. While the non-Hermiticity and decay of 4D resonances have traditionally been interpreted as open-boundary probability loss, Eq.~(38) reveals that the 4D outgoing radial flux is holographically dual to the probability current leaking into the compact fifth dimension ($J^5 \neq 0$). Thus, what appears in four dimensions as an open, decaying state obeying non-Hermitian outgoing boundary conditions is the direct projection of a closed, strictly unitary 5D bulk dynamics satisfying
}
\begin{equation}
S_{5D}^\dagger S_{5D} =  \mathbb{I},
\end{equation}
where $S_{5D}$ ia a 5D scattering matrix.

 Decomposing the channels into observable (4D) and hidden (extra-dimensional) components,
\begin{equation}
S_{\text{4D}}^\dagger S_{\text{4D}} + S_{\text{leak}}^\dagger S_{\text{leak}} =  \mathbb{I},
\end{equation}
the effective 4D transition matrix $T_{\text{4D}}$ satisfies
\begin{equation}
T_{\text{4D}} - T_{\text{4D}}^\dagger = i T_{\text{4D}}^\dagger T_{\text{4D}} - i S_{\text{leak}}^\dagger S_{\text{leak}}.
\end{equation}
Projecting onto forward scattering yields the generalized optical theorem:
\begin{equation}
\Im f_{\text{4D}}(0) = \frac{k}{4\pi} \left( \sigma_{\text{vis}} + \sigma_{\text{leak}} \right),
\end{equation}
where the invisible (leakage) cross section is given by
\begin{equation}
\sigma_{\text{leak}} = \frac{4\pi}{k} \Im f_{\text{leak}}(0) = \frac{\Phi_{\text{leak}}}{j_{\text{in}}},
\end{equation}
with $j_{\text{in}}$ being the incident probability flux.

Near a resonance pole, the forward scattering amplitude behaves as
\begin{equation}
f(0) \simeq \frac{1}{k} \frac{\Gamma/2}{E_R - E - i\Gamma/2},
\end{equation}
which yields
\begin{equation}
\Im f(0) = \frac{1}{k} \frac{(\Gamma/2)^2}{(E - E_R)^2 + (\Gamma/2)^2}.
\end{equation}
Thus, the optical theorem directly maps $\sigma_{\text{leak}}$ to the flux escaping into the extra dimension, providing a unified derivation of Eq.~\eqref{MainTheorem}.

It should be stressed that, although the probability flux is directly associated with the decay width $\Gamma$, the underlying unitarity is strictly preserved within our 5D framework. This framework establishes that the non-Hermiticity in 4D effective theories arises solely from neglecting the probability flux leaking into the hidden fifth dimension. In the Complex Scaling Method, the coordinate transformation $r \to r e^{i\theta}$ exposes resonant poles as complex energy eigenvalues. Geometrically, this complex rotation tilts the coordinate basis such that the extra-dimensional flux appears explicitly as the imaginary part of the energy eigenvalue.

This mechanism is a direct manifestation of Noether's theorem \cite{Noether1918}: the global $U(1)$ phase invariance $\Phi \to e^{i\alpha}\Phi$ of the five-dimensional Klein--Gordon field directly gives rise to the conserved 5D probability current density, $J_A$, in Eq.~\eqref{eq:5D_current}. This current strictly obeys the 5D local continuity equation, Eq.~\eqref{continuity}, thereby guaranteeing that probability (Noether charge) is globally conserved and that the 5D bulk dynamics remains strictly unitary. The 4D decay width $\Gamma$ is therefore the direct measure of the Noether current escaping into the compact extra dimension.

\section{Discussion \label{sec:discussion}}

Equation~\eqref{MainTheorem} bears a formal resemblance to the probability flux outflow equation in standard 4D quantum mechanics. Here, we briefly review the probability outflow in conventional 4D quantum mechanics in Minkowski spacetime and compare it with that in our 5D quantum mechanics in a warped spacetime.
In standard four-dimensional quantum mechanics, it is well known that the decay width $\Gamma$ of an unstable state with complex energy $E = E_R - i\Gamma/2$ represents the probability outflow rate. Integrating the conventional continuity equation $\partial_t \rho + \bm{\nabla} \cdot \mathbf{j} = 0$ over a large spatial volume $V_3$ bounded by a spherical surface $S_\infty$ at $r \to \infty$ directly yields
\begin{equation}
   \frac{dP(t)}{dt} = - \oint_{S_\infty} \mathbf{j} \cdot d\mathbf{S} = -\Gamma P(t),
   \quad \text{so that} \quad
   \Gamma = \frac{\oint_{S_\infty} \mathbf{j} \cdot d\mathbf{S}}{P}.
   \label{eq:standard_outflow}
\end{equation}
In this conventional picture, probability is irreversibly lost to the continuum at spatial infinity, which necessitates an open, effective non-Hermitian treatment.

\indent What we have established in this section is that an entirely analogous—yet conceptually distinct—conservation law holds within the five-dimensional geometric
 formulation. Rather than treating probability loss as an extrinsic breakdown of Hermiticity
  at spatial infinity, we  have proved above that this outflow rate is mathematically and
   physically identical to the probability flux leaking through the compact fifth dimension
    within a globally conservative 5D bulk.

\indent
Comparing Eq.~(\ref{eq:standard_outflow}) with Eq.~(38) illuminates the precise
 correspondence between the conventional quantum-mechanical explanation and our geometric framework: the outward spatial probability flux $\oint_{S_\infty} \mathbf{j}
  \cdot d\mathbf{S}$ in ordinary 3D space is holographically mapped onto the extra-dimensional flux $\int_{\Sigma_5} J^5 \, dS$. 

\indent
Therefore, our result does not merely reproduce the known fact that $\Gamma$ represents an outflow rate; rather, it reveals that the irreversible probability loss in 4D is the dimensional projection of a closed, globally unitary 5D dynamics ($\nabla_A J^A = 0$). The apparent non-Hermiticity in four dimensions arises solely because the observer disregards the probability current $J^5$ circulating through the compact extra coordinate.

 {Thus far, we have focused on the simplest single-channel case parameterized by a single radial coordinate $r$ to clearly introduce the geometric concept of quantum resonances and the physical origin of decay lifetimes within a Hermitian five-dimensional spacetime framework. This formulation can be naturally extended to three-body and many-body systems. For instance, in a three-body system such as the $^6\text{He}$ nucleus possessing an $\alpha + n + n$ three-cluster structure, the independent Jacobi coordinates $\{\bm{\xi}_1, \bm{\xi}_2\}$ in $\mathcal{M}_4$ are simultaneously complex-rotated in the CSM as $\bm{\xi}_j \to \bm{\xi}_j e^{iw}$ ($j=1,2$), where the total decay width is similarly defined in terms of the probability flux flowing into the extra dimension. An identical mechanism holds for general many-body systems.
}

 {As reviewed in Refs.~\cite{Myo2026,Myo2014}, standard CSM has generally been unable---despite some notable attempts reported in Refs.~\cite{Ho1983,Moiseyev1998}---to calculate partial decay widths. Within our geometric picture, this limitation arises because a uniform complex rotation excites Kaluza--Klein modes in all decay channels simultaneously. 
However, as revealed in the previous section, since the physical substance of decay widths corresponds to the excitation of Kaluza--Klein modes, the partial width $\Gamma_i$ for a specific decay channel is defined by selectively exciting the Kaluza--Klein mode only in the $i$-th channel within the present warped spacetime. The resulting outgoing probability flux in each asymptotic channel then flows into the extra fifth dimension compactified on $S^1$.

 {Crucially, because the five-dimensional metric [Eq.~\eqref{metric}] is block-diagonal with no off-diagonal cross-terms mixing the four-dimensional Minkowski spacetime $\mathcal{M}_4$ (with metric $\eta_{\mu\nu}$) and the extra coordinate ($g_{55} = r^2$), the geometric definition of the fifth dimension remains intact regardless of the specific structure of the equations in $\mathcal{M}_4$---whether they are single-channel or multi-channel coupled-channel equations. Consequently, for three-body and many-body systems where the CSM has been remarkably successful in calculating decay widths, the present geometric approach is directly applicable. In the same vein, the conventional non-Hermiticity problem associated with the disparate boundary conditions satisfied by the effective Hamiltonian $H$ and its Hermitian conjugate $H^\dagger$ in $\mathcal{M}_4$ \cite{Moiseyev1998} can be naturally understood within the unitary dynamics of this higher-dimensional warped spacetime.
}

 {Finally, we discuss the distinctive features of the extra dimension in our five-dimensional warped metric, Eq.~\eqref{eq:5D_metric}.}
 Unlike standard Kaluza--Klein theories \cite{Kaluza1921,Klein1926a,Klein1926b} that postulate an absolute, fixed compactification radius, the extra dimension introduced here possesses a position-dependent metric component $g_{55} = r^2$. This establishes a scale-dependent compactification radius,
\begin{equation}
R_{\text{KK}}(r) = r,
\end{equation}
which dynamically adjusts to the characteristic spatial scale of the physical system. Correspondingly, the typical Kaluza--Klein excitation energy scales inversely with the radius:
\begin{equation}
E_{\text{KK}} \sim \frac{\hbar c}{R_{\text{KK}}}.
\end{equation}
Consequently, this emergent extra dimension operates as a relative spacetime framework that seamlessly spans from atomic and molecular autoionization scales ($R_{\text{KK}} \sim 10^{-10}\,\text{m}$, $E \sim \text{eV}$) down to nuclear and hadronic resonance regimes ($R_{\text{KK}} \sim 10^{-15}\,\text{m}$, $E \sim \text{MeV}$--$\text{GeV}$).

 {

Since unitarity---the conservation of probability flux---is a fundamental principle of nature on par with the conservation laws of energy, momentum, and angular momentum, which arise as the consequences of translational and rotational invariances in Minkowski spacetime $\mathcal{M}_4$ via Noether's theorem \cite{Noether1918}, and considering that probability unitarity is likewise a direct consequence of Noether's theorem for the $U(1)$ symmetry in a five-dimensional spacetime with a compact extra dimension $S^1$, the ubiquity of resonances across diverse physical scales strongly suggests that nature favors a five-dimensional universe endowed with a dynamical extra dimension, rather than a strictly four-dimensional spacetime devoid of it.

\section{Conclusions \label{sec:conclusion}}

In this work, we have proposed a novel geometrical formulation of quantum resonance phenomena based on a scale-dependent five-dimensional spacetime. Unlike conventional Kaluza--Klein theories that assume a universal, fixed compactification radius, the metric proposed here, $ds^2 = g_{\mu\nu} dx^\mu dx^\nu + r^2 dw^2$, features a position-dependent extra dimension whose effective geometry naturally adapts to the characteristic scale of the quantum system.

Starting from the 5D covariant Klein--Gordon equation, dimensional reduction via Kaluza--Klein mode expansion yields a 4D radial equation that is mathematically identical to the standard resonance equation subject to  {Siegert's} outgoing-wave boundary condition. Furthermore, this framework establishes that the Complex Scaling Method (CSM) is not a mere mathematical trick, but the geometric projection of intrinsically Hermitian, unitary 5D dynamics onto ordinary 4D spacetime.

The principal result of this work is the exact proof that the decay width $\Gamma$ of a quantum resonance corresponds precisely to the probability flux escaping into the extra fifth dimension. Consequently, the finite lifetime of an unstable state reflects higher-dimensional probability conservation rather than a fundamental breakdown of Hermiticity. From this perspective, quantum resonances are not transient or non-Hermitian anomalies, but the natural four-dimensional shadows of stationary states residing in a unitary five-dimensional universe.


\end{document}